\documentclass[twocolumn,aps,prl,superscriptaddress,longbibliography,10pt]{revtex4-2}

\usepackage{graphicx,color}
\usepackage[small,bf]{caption}
\usepackage[subrefformat=parens, labelformat=parens]{subcaption}
\usepackage[version=3]{mhchem}
\usepackage{amsfonts}
\usepackage[normalem]{ulem}
\usepackage{siunitx}
\usepackage{comment}
\usepackage[percent]{overpic}
\usepackage[colorlinks=true,citecolor=blue,linkcolor=blue,urlcolor=blue]{hyperref}

\def\U#1{{\rm #1}} 
\def\u#1{_{\rm #1}}
\newcommand{\ket}[1]{| #1 \rangle}

\newcommand{\expect}[1]{\left\langle #1 \right\rangle}

\DeclareRobustCommand{\erase}{\bgroup\markoverwith{\textcolor{red}{\rule[.5ex]{2pt}{0.4pt}}}\ULon}

\begin{document}

\title{\fontfamily{ptm}\selectfont\bfseries
  Densely frequency-multiplexed nonclassical two-photon interference with independent sources}


\author{Kurama Hirano}
 \email{hirano-kurama@qi.mp.es.osaka-u.ac.jp}
\affiliation{%
Graduate School of Engineering Science, The University of Osaka, Toyonaka, Osaka 560-8531, Japan
}
\author{Takashi Yamamoto}
\affiliation{%
Graduate School of Engineering Science, The University of Osaka, Toyonaka, Osaka 560-8531, Japan
}
\affiliation{%
Center for Quantum Information and Quantum Biology, The University of Osaka, Toyonaka, Osaka 560-0043, Japan
}
\author{Rikizo Ikuta}
\affiliation{%
Graduate School of Engineering Science, The University of Osaka, Toyonaka, Osaka 560-8531, Japan
}
\affiliation{%
Center for Quantum Information and Quantum Biology, The University of Osaka, Toyonaka, Osaka 560-0043, Japan
}


\begin{abstract}
Interference between independently generated photons in many closely spaced frequency channels is essential for densely frequency-multiplexed quantum networks.
Cavity-enhanced photon-pair sources naturally provide many narrowline modes, but the resonance frequencies of independent cavities must match across these modes.
Nonclassical interference between such sources has so far been demonstrated only in a single mode.
Here, we demonstrate nonclassical two-photon interference between telecom photons from independent cavity-enhanced sources spectrally matched over approximately 80 modes spaced by \SI{6.1}{GHz}, about one-eighth of the spacing in previous multichannel experiments with independent sources.
Hong--Ou--Mandel measurements in adjacent and widely separated channels yield an average visibility of 0.85, above the classical bound.
We further show that temporal postselection tailored to the exponential wavepackets of heralded photons can increase the coincidence rate while preserving temporal indistinguishability.
These results provide a basis for densely multiplexed entanglement swapping.
\end{abstract}

\maketitle

\section{Introduction}
Entanglement distribution between distant users is a central task of quantum networks~\cite{Kimble2008,Wehner2018,Azuma2023}, supporting applications in secure communication, distributed quantum computing, and networked quantum sensing.
Spontaneous parametric down-conversion~(SPDC) is widely used to generate entangled photon pairs at telecom wavelengths compatible with optical fiber networks~\cite{Aktas2016,Mueller2024}.
Its broad emission spectrum naturally supports frequency multiplexing, allowing entanglement to be distributed over multiple frequency channels through shared optical infrastructure 
using existing wavelength-division multiplexing~(WDM) technology~\cite{Wengerowsky2018,Joshi2020,Zhong2026}. 
This approach has enabled high-rate entanglement-based quantum key distribution~(QKD) as well as multi-user QKD networks using wavelength-division multiplexing.

\begin{figure}[t]
  \centering
  \begin{overpic}[scale=0.16]{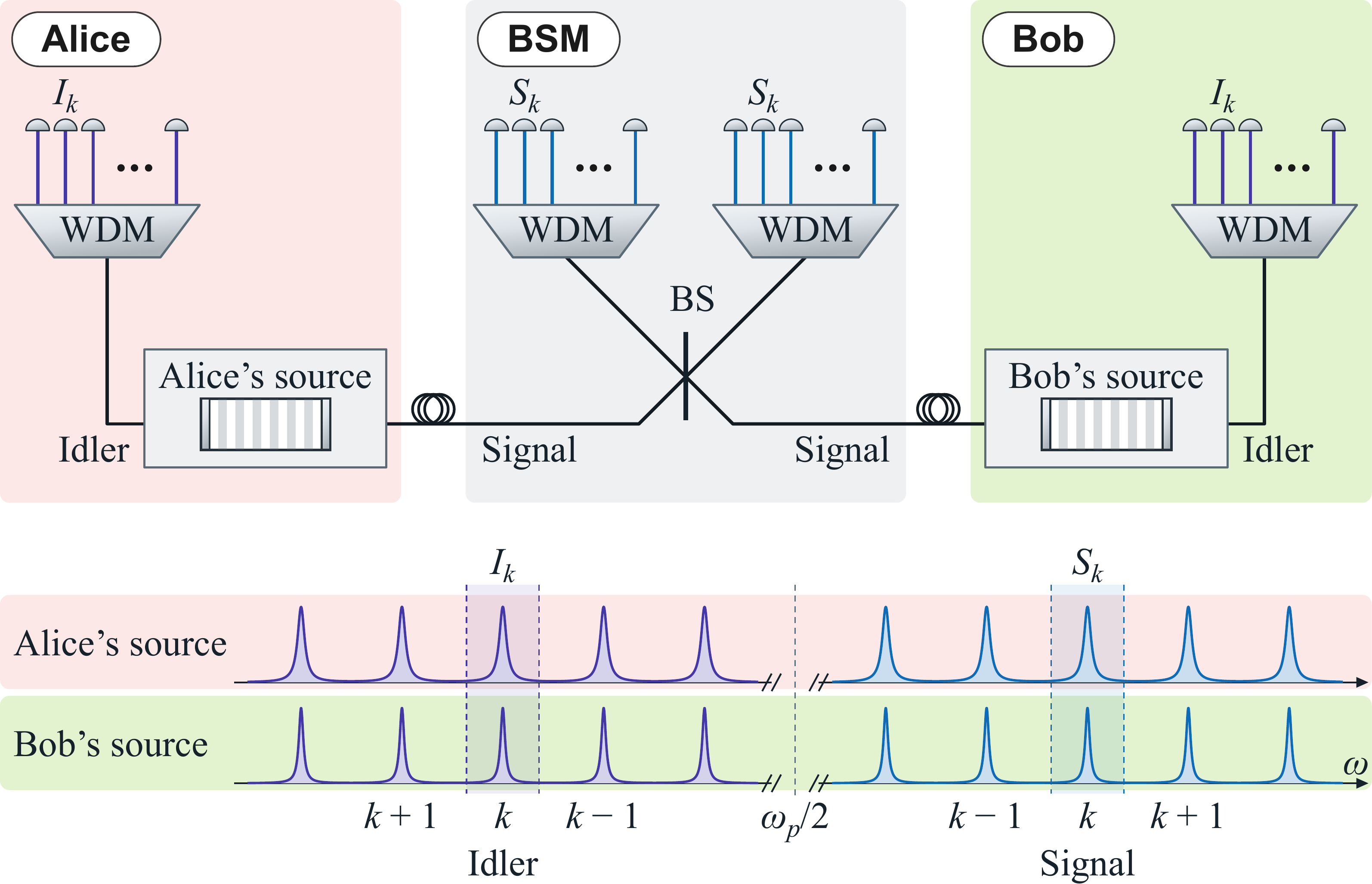}
    \put(0,66){\textbf{(a)}}
    \put(0,22){\textbf{(b)}}
  \end{overpic}
   \caption{
   (a) Concept of entanglement swapping 
    using independent cavity-enhanced SPDC sources. 
    (b) Selection of corresponding frequency channels from the two cavity-enhanced SPDC photon pairs. 
    The filter passbands are much wider than the cavity-mode linewidths, allowing individual channels to be selected without substantially narrowing their spectra, in contrast to channel selection from broadband SPDC emission.
    }
    \label{fig:concept}
\end{figure}

An important step toward extending these networks is high-fidelity entanglement swapping between independent frequency-multiplexed photon-pair sources, which relies on high-visibility Hong--Ou--Mandel~(HOM) interference within each frequency channel. 
The conceptual setup is shown in Fig.~\ref{fig:concept}(a). 
This requires extending the single-channel Bell-state measurements~(BSMs) used in earlier experiments~\cite{Pan1998,Halder2007,Tsujimoto2018} to frequency-resolved BSMs performed in parallel across corresponding channels of the two sources.
Such BSMs are a key building block for quantum repeaters~\cite{Sangouard2011,Azuma2015} 
and
multi-user quantum networks~\cite{Liu2024,Huang2026}.
When combined with channel-selective quantum frequency
conversion~\cite{Arizono2026,Murakami2026},
they also provide a basis for zero-added-loss multiplexing~(ZALM)
architectures~\cite{Chen2023,Tsujimoto2026}.

Frequency-multiplexed entanglement swapping at telecom wavelengths has recently been demonstrated across 16 channels using broadband photon-pair sources and dense WDM~(DWDM) filters with a channel spacing of \SI{50}{GHz}~\cite{Tsujimoto2026}. 
In this approach, spectral filters select channels from the broadband emission spectrum, providing flexibility in choosing the channel frequencies.
For spectrally correlated photon pairs, spectral filtering can also improve the purity of heralded photons, but this can reduce the heralding efficiency~\cite{Meyer-Scott2017}. 
Denser channel spacing allows more BSMs to be performed in parallel within a given emission bandwidth. 
For broadband sources with channels defined by spectral filtering, however, denser spacing generally requires narrower filter passbands to resolve neighboring channels, reducing the collected pair flux per channel for a fixed source spectrum.

Cavity-enhanced SPDC provides an alternative by directly generating biphoton frequency combs with narrow, regularly spaced modes over a broad spectral range~\cite{Kuklewicz2006,Pomarico2009,Chang2025}.
In particular, a singly resonant configuration~\cite{Ikuta2019,Yamazaki2022} avoids the mode clustering that can arise from dispersion-induced differences between the signal and idler free spectral ranges~\cite{Pomarico2012}, enabling a large number of frequency channels.
The cavity defines the mode frequencies and linewidths, while external filters select individual channels.
Even at gigahertz-scale channel spacings, the filter passbands can remain much wider than the mode linewidths, allowing channel selection without substantially truncating the photon spectra.
In the time domain, the narrow cavity linewidths correspond to long photon coherence times, relaxing the timing-resolution requirements for heralding.
Under continuous-wave~(CW) pumping, time-resolved heralding can therefore
provide high temporal-mode purity
~\cite{Halder2007,Tsujimoto2017,Baghdasaryan2026}.
For cavity-enhanced sources, 
this can be achieved without further narrowing the channel-selection filters as shown in Fig.~\ref{fig:concept}(b), helping preserve heralding
efficiency.

The multimode structure of cavity-based sources has been exploited to generate and process entanglement across many frequency modes~\cite{Reimer2016,Yamazaki2022,Fujimoto2022,Zhang2023,Lu2025}.
Experiments using photons from a single cavity share a common set of resonances, whereas entanglement swapping between independent nodes requires interference between photons generated in separate cavities.
HOM interference and entanglement swapping between independent cavity-based sources have already been demonstrated~\cite{Faruque2018,Llewellyn2020,Samara2020,Wu2026,Chen2026}.
Extending these operations to dense frequency multiplexing requires high indistinguishability across many closely spaced channels.
Because each cavity independently determines its resonance frequencies and linewidths, matching a single channel does not by itself ensure matching across the comb.
Both spectral and temporal mode matching must therefore be assessed across the multiplexed channels.

Here, we demonstrate nonclassical HOM interference in individually resolved frequency channels spaced by \SI{6.1}{GHz}, using two independent periodically poled lithium niobate waveguide resonators~(PPLN-WRs) 
with passively matched free spectral ranges. 
This channel spacing is approximately one-eighth of the \SI{50}{GHz} DWDM grid spacing commonly used with broadband sources~\cite{Tsujimoto2026},
and to the best of our knowledge, the smallest so far reported for frequency-multiplexed non-classical two-photon interference between independent sources. 
To test for spectral mismatch that accumulates across the comb, we measure both adjacent and widely separated frequency channels. The measured visibilities are consistently high, with an average of 0.85, well above the classical bound of 0.5. These results, together with the matched free spectral ranges, indicate that high photon indistinguishability is maintained across the approximately 80 frequency channels spanned by the measurements.

\section{Results}
\subsection{Experimental setup}
\begin{figure*}[t]
 \begin{center}
   \scalebox{0.28}{\includegraphics{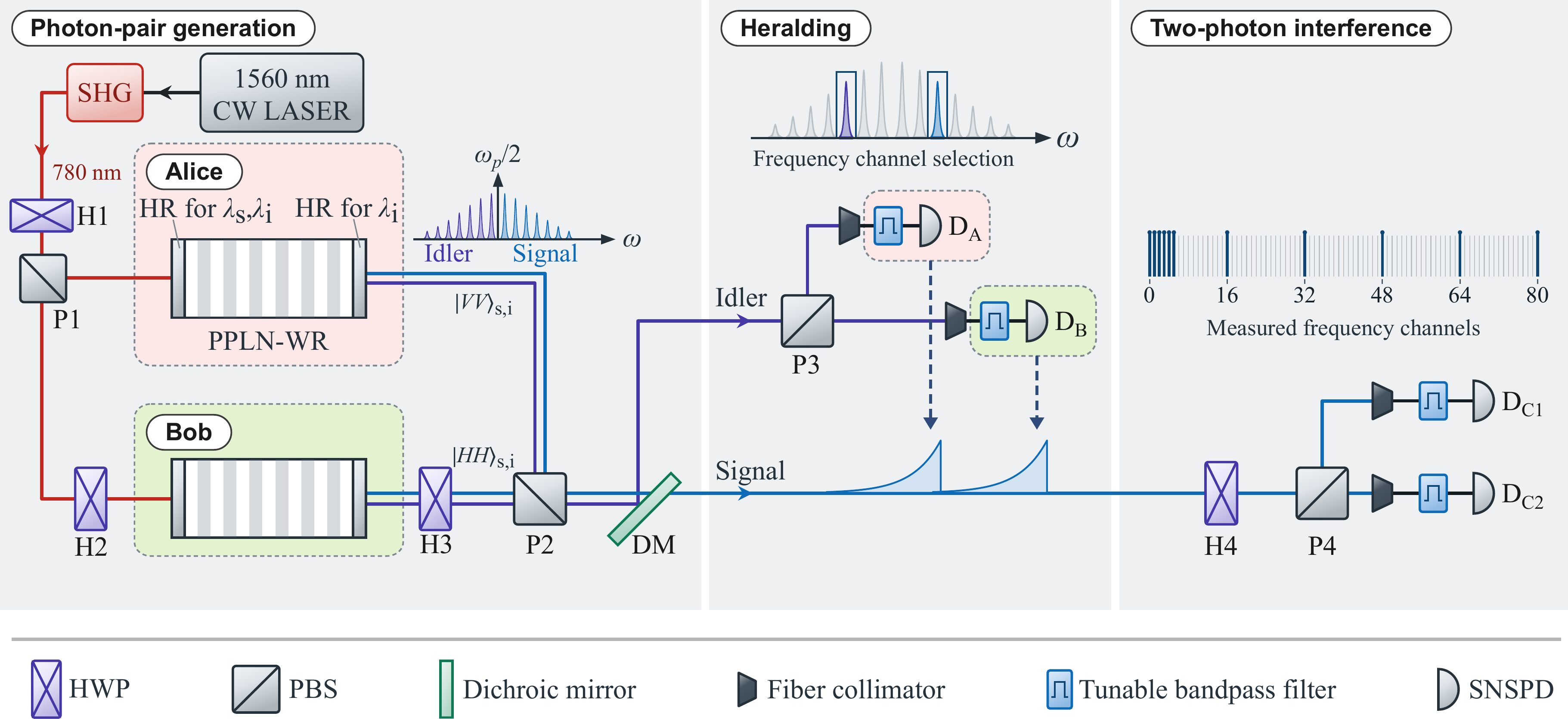}}
   \caption{
    Experimental setup comprising photon-pair generation, heralding, and two-photon interference stages.
    The frequency-channel diagram in the final stage indicates the six adjacent channels and the six channels spaced by $16\times\mathrm{FSR}$ selected for the two-photon interference measurements.
    The heralding time references for $\U{D}\u{A}$ and $\U{D}\u{B}$ 
    are shown offset for clarity but are aligned in the experiment. 
  }
    \label{fig:setup}
 \end{center}
\end{figure*}
The experimental setup is illustrated in Fig.~\ref{fig:setup}. 
In the photon-pair generation stage, 
the pump light at \SI{780}{nm} for the SPDC is prepared by second harmonic generation~(SHG) of a CW light at \SI{1560}{nm}. 
The \SI{780}{nm} pump light, whose polarization is adjusted using a half-wave plate~(HWP, H1), is split at a polarizing beamsplitter~(PBS, P1) into two optical paths for Alice's and Bob's photon-pair sources. 
The transmitted horizontally~(H) polarized pump light is rotated to vertical~(V) polarization by an HWP~(H2). 
Each V-polarized pump light is focused into the corresponding PPLN-WR to generate a biphoton frequency comb through singly resonant SPDC. 
The signal/idler photons are generated at below/above 1560 nm. 
The signal photons centered at \SI{1540}{nm} are nonresonant, 
whereas the idler photons centered at \SI{1581}{nm} resonate with the cavity. 
The details of the PPLN-WR are described in the Methods section. 
After the PPLN-WR, 
the polarization of Bob's photon pairs is rotated from V to H by an HWP~(H3). 
The two biphoton frequency combs are combined at a PBS~(P2), 
and the signal and idler photons are separated by a dichroic mirror~(DM). 

In the heralding stage, 
the idler photons from Alice and Bob are routed by a PBS~(P3) to separate  detectors $\U{D}\u{A}$ and $\U{D}\u{B}$, respectively, 
and their detection heralds the corresponding signal photons.
In the two-photon interference stage, 
the heralded signal photons pass through an HWP~(H4) followed by a PBS~(P4), 
whose two outputs are monitored by detectors $\U{D}\u{C1}$ and $\U{D}\u{C2}$ for polarization-based HOM measurements. 

To resolve individual frequency channels, 
tunable bandpass filters~(BPFs) with a bandwidth of 
\SI{6.0}{GHz}
are placed before the four detectors and tuned to the selected signal and idler wavelengths. 
All four detectors are superconducting nanowire single-photon detectors~(SNSPDs), with quantum efficiencies of approximately \SI{70}{\%}. 

\subsection{Experimental result}

\begin{figure}[t]
  \centering
  \begin{subfigure}{0.45\textwidth}
    \begin{overpic}[width=\textwidth]{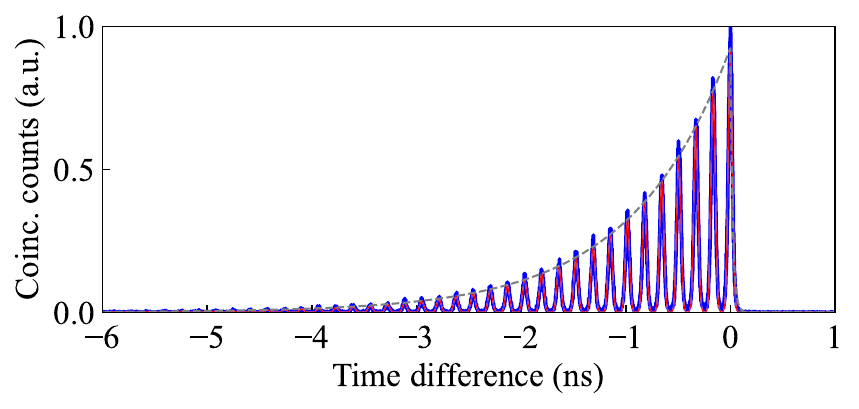}
      \put(-5,43){\textbf{(a)}\label{fig:combup}}
    \end{overpic}
  \end{subfigure}
  \begin{subfigure}{0.45\textwidth}
    \begin{overpic}[width=\textwidth]{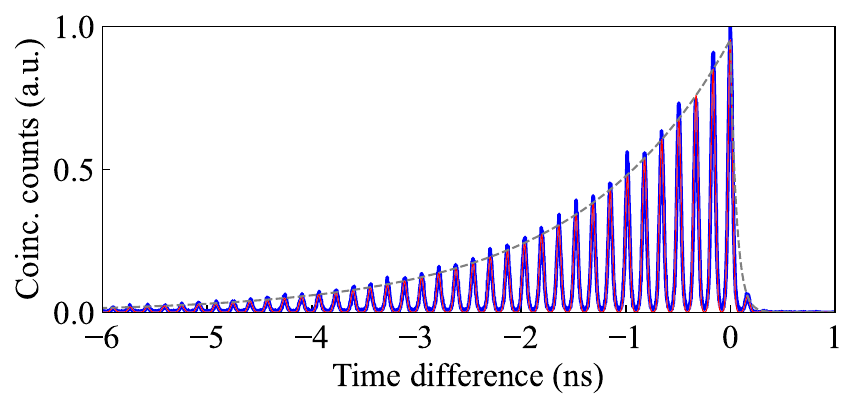}
      \put(-5,43){\textbf{(b)}\label{fig:comblow}}
    \end{overpic}
  \end{subfigure}
    \caption{
    Measured coincidence counts for photon pairs generated by Alice and Bob. 
    The time difference represents the signal-photon arrival time 
    relative to the heralding idler detection, which provides the start trigger.
    The estimated FSR is \SI{6.10}{GHz} for both photon-pair sources.
    The FWHMs of Alice's and Bob's sources are \SI{169}{MHz} and \SI{111}{MHz}, respectively.}
\label{fig:comb}
\end{figure}
We characterized the frequency spacing and individual mode linewidths of the biphoton frequency combs generated by the two PPLN-WRs through time-resolved coincidence measurements. 
The signal and idler photons were filtered around \SI{1540}{nm} and \SI{1581}{nm}, respectively, using BPFs with a bandwidth of \SI{1}{nm} 
covering multiple comb lines. 
With the HWP~(H4) set to $0^\circ$, the heralded signal photons 
from Alice and Bob were detected by $\U{D}\u{C1}$ and $\U{D}\u{C2}$, respectively. 
The arrival-time histograms of the heralded signal photons of Alice and Bob, 
with the corresponding idler detections defining the time origin, 
are shown in Figs.~\ref{fig:comb}(a) and (b), respectively. 
Both coincidence histograms exhibit oscillations with an exponentially rising envelope. This behavior is characteristic of the biphoton frequency combs generated by the singly resonant PPLN-WRs~\cite{Ikuta2019}. 
We fitted the data to a theoretical model incorporating the free spectral range~(FSR), 
the full width at half maximum~(FWHM) of each comb line, and detector timing jitter~(see Methods section). 
The fits yield an FSR of \SI{6.10}{GHz} for both sources and linewidths of $\Delta\nu\u{A}=\SI{169}{MHz}$ and $\Delta\nu\u{B}=\SI{111}{MHz}$ 
for Alice's and Bob's sources, respectively. 
The fitted detector timing jitter is approximately \SI{14.5}{ps}, 
well below the oscillation period of $1/\mathrm{FSR}\sim\SI{164}{ps}$, 
providing sufficient temporal resolution for these measurements. 
The close agreement between the FSRs allows the frequency modes of the two sources to be aligned simultaneously over a broad spectral range.
Despite the difference in linewidth, 
the calculated mode overlap is 0.96 even without temporal postselection,  assuming matched central frequencies and aligned temporal peaks. 
Temporal postselection can further improve this overlap, 
as discussed in the Discussion section. 

\begin{figure}[t]
  \centering
  \begin{overpic}[scale=0.12]{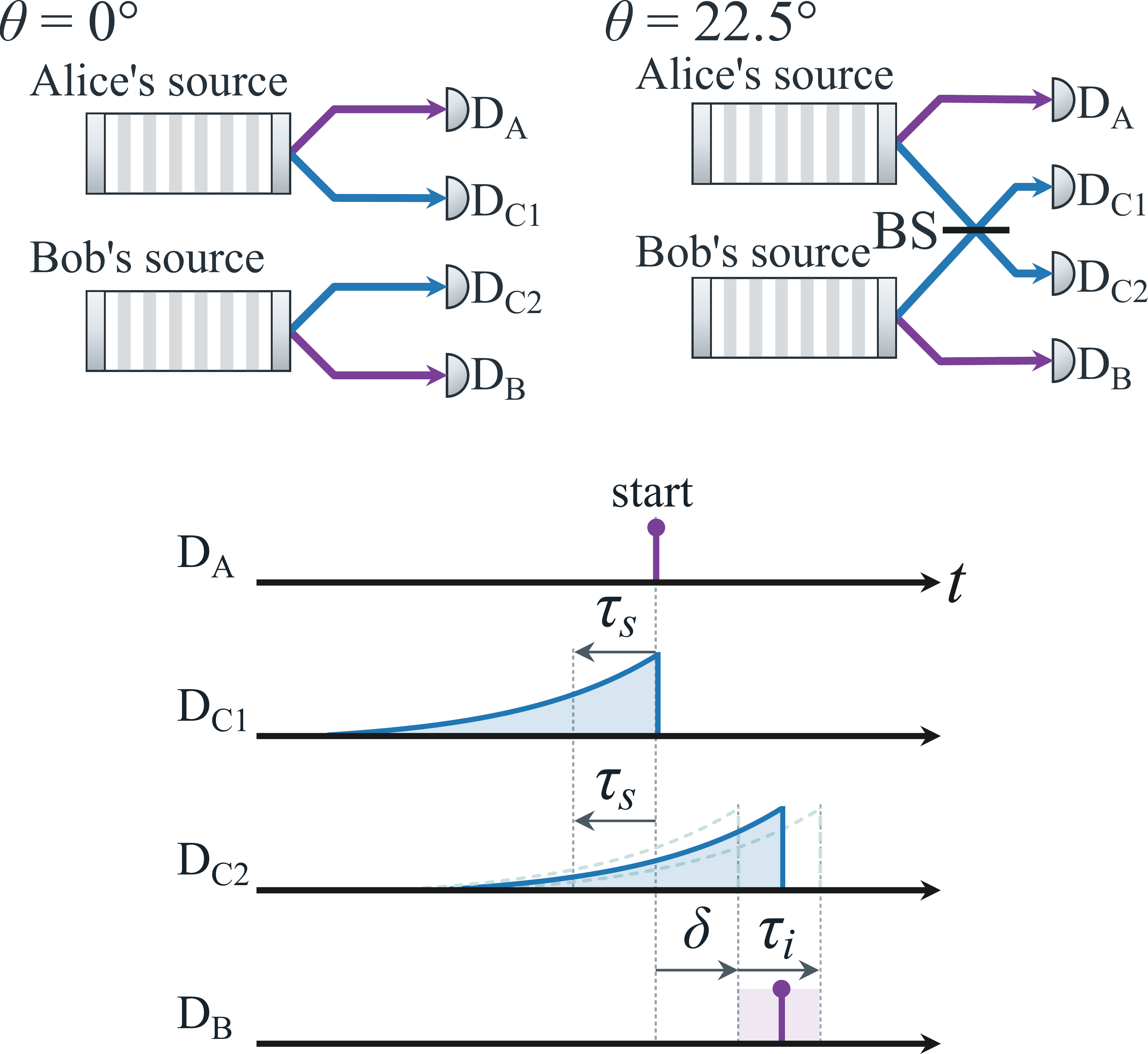}
    \put(-6,90){\textbf{(a)}}
    \put(10,48){\textbf{(b)}}
  \end{overpic}

  \caption{
    Polarization-based HOM measurements and coincidence-window configuration.
    (a) Equivalent optical configurations for HWP~(H4) angles of $\theta=0^\circ$ and $22.5^\circ$, corresponding to the measurements of $N_{\perp}$ and $N_{\parallel}$, respectively.
    The latter configuration is equivalent to mixing the two signal photons at a balanced beamsplitter, while the idler photons are detected separately.
    (b) Temporal selection of the heralding idler and heralded signal photons 
    for $\theta=0^\circ$. 
    The idler detection at $\U{D}\u{A}$ defines the time origin. 
    The idler window at $\U{D}\u{B}$ has width $\tau_i$ and begins at a delay $\delta$ relative to this reference. 
    Signal detections at $\U{D}\u{C1}$ and $\U{D}\u{C2}$ are accepted within a common window of width $\tau_s$ ending at the peak of Alice's heralded signal wavepacket.
    For the frequency-resolved HOM measurements, 
    $\delta=0$ and $\tau_s = \tau_i = \SI{500}{ps}$.
    }
  \label{fig:4fold_setup}
\end{figure}

\begin{figure}[t]
  \centering
  \begin{subfigure}{0.45\textwidth}
    \begin{overpic}[width=\textwidth]{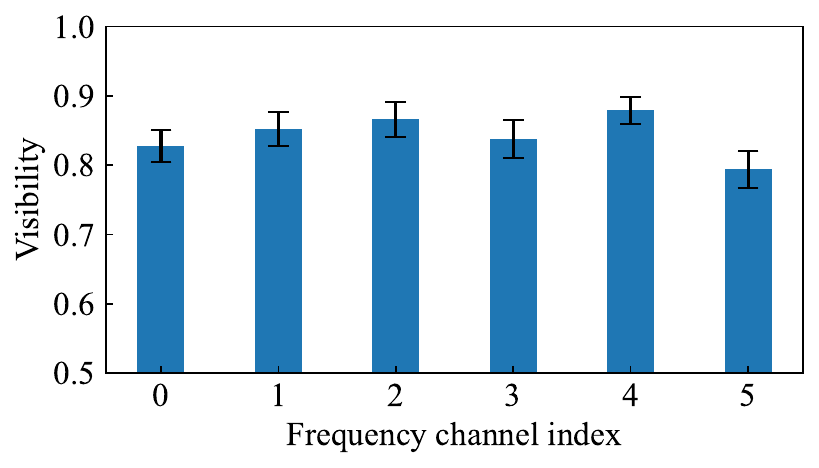}
      \put(0,54){\textbf{(a)}\label{fig:4foldfine}}
    \end{overpic}
  \end{subfigure}
  \begin{subfigure}{0.45\textwidth}
    \begin{overpic}[width=\textwidth]{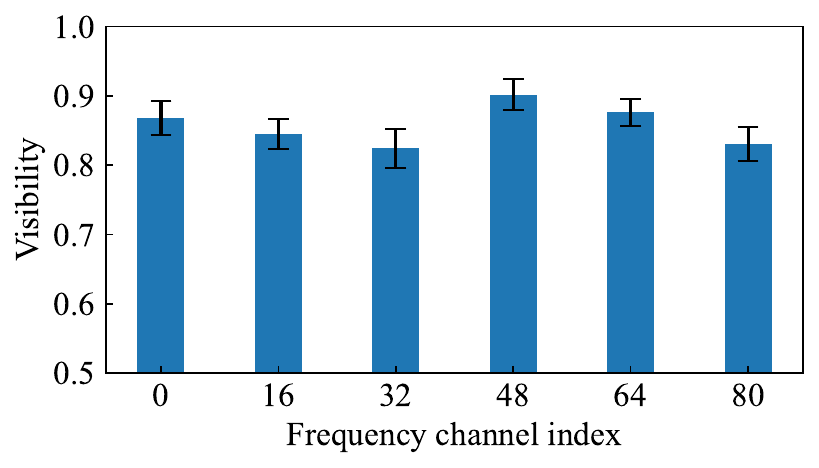}
      \put(0,54){\textbf{(b)}\label{fig:4foldcoa}}
    \end{overpic}
  \end{subfigure}
\caption{
  Frequency-resolved HOM interference visibilities obtained from fourfold coincidence measurements.
  (a) Results for six adjacent channels.
  (b) Results for six channels sampled at intervals of $16\times\mathrm{FSR}$,
  spanning a spectral range containing 81 frequency channels.
  Error bars represent one standard deviation, estimated from Poisson statistics of the fourfold coincidence counts.
}
  \label{fig:4fold}
\end{figure}
\vspace{\baselineskip}
We measured polarization-based HOM interference between heralded signal photons from Alice's and Bob's PPLN-WRs in individual frequency channels.
To select the same channel from both sources, we tuned the center frequencies of the BPFs in integer multiples of the FSR (\SI{6.1}{GHz}), shifting the signal and idler filters in opposite directions.
The two signal photons heralded by idler detections at Alice and Bob are ideally in the state $\ket{1_H1_V}$. 
The coincidence counts between SNSPDs $\U{D}\u{C1}$ and $\U{D}\u{C2}$ measured at HWP~(H4) angles of $0^\circ$ and $22.5^\circ$ are denoted by $N_{\perp}$ and $N_{\parallel}$, respectively. 
At $22.5^\circ$, the HWP mixes the H and V polarization modes, 
ideally transforming $\ket{1_H1_V}$ into $(\ket{2_H0_V}-\ket{0_H2_V})/\sqrt{2}$ 
and suppressing coincidences between the two detectors. 
The equivalent optical configurations are shown in Fig.~\ref{fig:4fold_setup}(a).

Unlike pulsed pumping, CW pumping provides no timing reference for photon-pair generation~\cite{Halder2007,Tsujimoto2017,Baghdasaryan2026}. In our experiment, the idler detection at $\U{D}\u{A}$ on Alice's side provides the start trigger for the time-to-digital converter~(TDC), 
as illustrated in Fig.~\ref{fig:4fold_setup}(b). 
For symmetric Gaussian wavepackets, centering a detection window on the wavepacket peak is a natural choice.
In the present singly resonant sources, however, detection of a resonant idler photon heralds a non-resonant signal photon with a one-sided, exponentially rising temporal profile.
The coincidence-window positions are set to account for this temporal asymmetry.
The idler photon on Bob's side is selected at $\U{D}\u{B}$ within a window of width $\tau_i=\SI{500}{ps}$ beginning at the TDC start time. 
Signal detection events at $\U{D}\u{C1}$ and $\U{D}\u{C2}$ are accepted within a common window of width $\tau_s=\SI{500}{ps}$ ending at the peak of the signal wavepacket heralded by the detection at $\U{D}\u{A}$. 
These windows are shorter than the cavity photon lifetimes 
$1/(2\pi\Delta\nu)$ of approximately \SI{0.94}{ns} and \SI{1.43}{ns} for Alice and Bob, respectively.

Using the fourfold coincidence counts obtained with these windows, we evaluated the interference visibility, 
defined as $V = 1 - N_{\parallel}/N_{\perp}$. 
Figure~\ref{fig:4fold}(a) shows the visibilities for six adjacent frequency channels with signal wavelengths around \SI{1540}{nm}.
The average visibility is 0.84, with all six values well above the classical bound of $V=0.5$. 
This bound is derived for our polarization-based HOM configuration in Eq.~(\ref{eq:classical}) in the Methods section. 
To examine interference over a broader spectral range, 
we also measured six channels at intervals of $16\times\mathrm{FSR}$. 
The visibilities shown in Fig.~\ref{fig:4fold}(b) remain well above the classical bound at all sampled channels, with an average value of 0.86. 
The results for the adjacent and widely separated frequency channels, 
which are illustrated 
in the two-photon interference stage of Fig.~\ref{fig:setup}, suggest that high-visibility nonclassical interference can be obtained in any of the approximately 80 frequency modes within this range.

\section{Discussion}
\begin{figure}[t]
  \centering
  \begin{subfigure}{0.45\textwidth}
    \begin{overpic}[width=\textwidth]{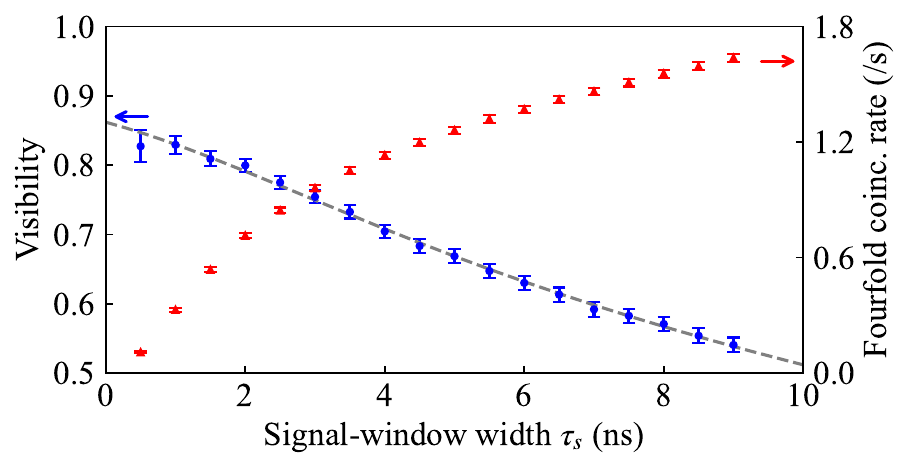}
      \put(0,48){\textbf{(a)}\label{fig:vtaus}}
    \end{overpic}
  \end{subfigure}
  \begin{subfigure}{0.45\textwidth}
    \begin{overpic}[width=\textwidth]{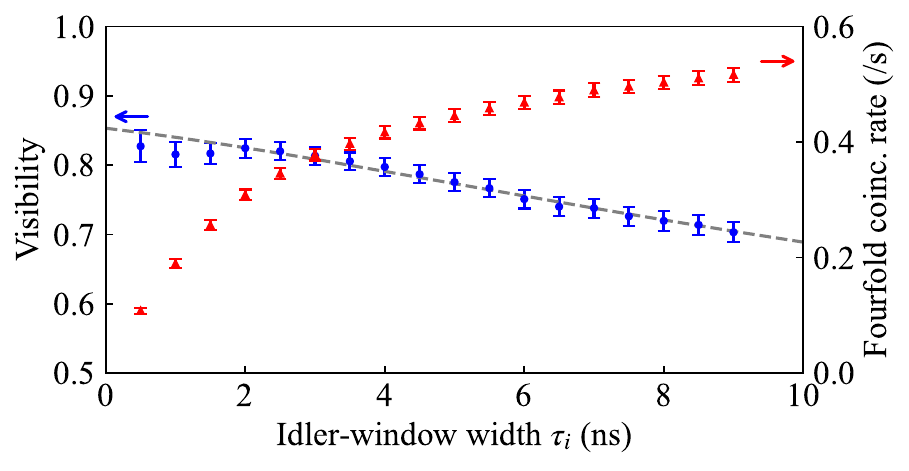}
      \put(0,48){\textbf{(b)}\label{fig:vtaui}}
    \end{overpic}
  \end{subfigure}
  \caption{
    Coincidence-window dependence of the interference visibility and fourfold coincidence rate. 
    (a) Dependence on $\tau_s$ with $\tau_i=\SI{500}{ps}$.
    (b) Dependence on $\tau_i$ with $\tau_s=\SI{500}{ps}$.
    Blue circles~(left axes) and red triangles~(right axes) show the observed visibilities and fourfold coincidence rates, respectively.
    Gray dashed curves show fits to the visibility data using the model 
    described in the Methods section, with the same parameter values for both panels. 
    }
\label{fig:tau_vis}
\end{figure}
In the following, we discuss how the widths and relative positions of the coincidence windows affect the interference visibility. 
The common signal window $\tau_s$ selects the portions of the heralded wavepackets contributing to the coincidence counts, 
whereas the idler window $\tau_i$ determines the range of relative heralding times.
Figures~\ref{fig:tau_vis}(a) and (b) show the dependence on the signal- and idler-window widths, respectively, with the other window fixed at \SI{500}{ps}.
For Fig.~\ref{fig:tau_vis}(a), 
as the signal window is widened to \SI{9}{ns}, the visibility decreases from $0.83$ to $0.54$. 
On the other hand, for Fig.~\ref{fig:tau_vis}(b), 
over the same range of idler-window widths, 
the visibility decreases more gradually, from $0.83$ to $0.70$, with an approximately linear dependence.

The interference visibility depends on both the mode overlap between photons from the two sources and their photon-number statistics, including the contributions from multipair emission and background photons.
We first assess the contribution of mode mismatch.
For source $i$~($i=\U{A},\U{B}$), the normalized temporal envelope of the heralded signal photon is
\begin{align}
  \psi_i(t)=\sqrt{2\pi\Delta\nu_i}\,e^{\pi\Delta\nu_i t}\Theta(-t),
  \label{eq:wp}
\end{align}
where the wavepacket peak defines the time origin and $\Theta(t)$ is the Heaviside step function.
Assuming matched central frequencies and aligned temporal peaks at $t=0$, 
the mode overlap integrated over the entire wavepackets is
\begin{align}
  M_\infty
  = \frac{4\Delta\nu\u{A}\Delta\nu\u{B}}
  {(\Delta\nu\u{A}+\Delta\nu\u{B})^2}
  \simeq 0.96.
  \label{eq:M}
\end{align}
Thus, even without temporal postselection, 
the overlap remains high despite the different source linewidths. 
For the common signal window $-\tau_s\leq t\leq0$, the postselected mode overlap remains bounded below by $M_\infty\simeq0.96$, approaching unity as the window narrows.
Thus, even for a wide signal window, linewidth mismatch contributes only weakly to the observed visibility reduction.

\begin{figure}[t]
  \centering
  \begin{subfigure}{0.45\textwidth}
    \begin{overpic}[width=\textwidth]{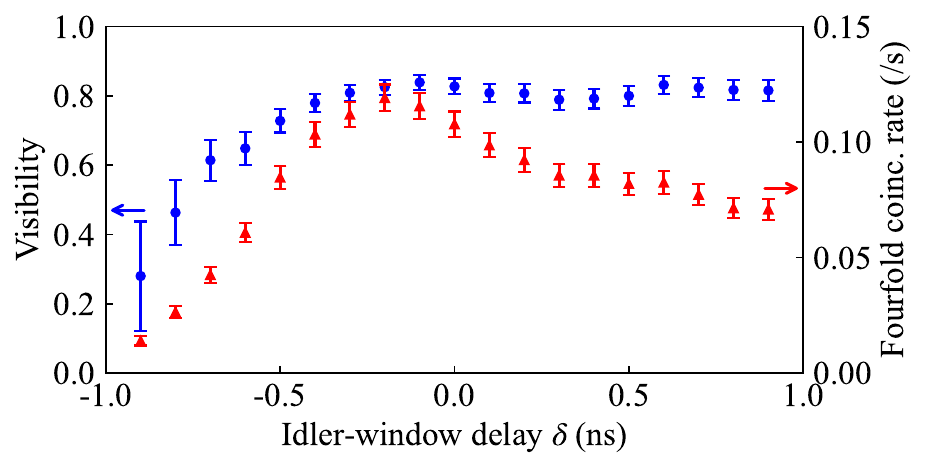}
    \end{overpic}
  \end{subfigure}
    \caption{
    Dependence of the interference visibility and fourfold coincidence rate 
    on $\delta$. 
    Blue circles~(left axis) and red triangles~(right axis) show the observed visibilities and fourfold coincidence rates, respectively.
    The visibility remains nearly constant around 0.8 over the positive-$\delta$ range, whereas it decreases for negative $\delta$. 
    }
\label{fig:delta}
\end{figure}
The finite range of relative heralding times does not introduce an additional mode mismatch under the window configuration used here. 
With $\tau_s$ fixed, the common signal window samples the exponential portions of both wavepackets even when Bob's heralding detection is delayed by $t_h\geq 0$ relative to Alice's heralding detection, as seen in Fig.~\ref{fig:4fold_setup}(b). 
Within this window, the shift simply multiplies Bob's wavepacket by $e^{-\pi\Delta\nu\u{B}t_h}$ from Eq.~(\ref{eq:wp}), which cancels upon normalization.
Averaging over the accepted heralding times therefore leaves the postselected mode overlap unchanged.
This insensitivity to heralding-time shifts is a property of exponential wavepackets associated with Lorentzian cavity responses and does not generally hold for Gaussian wavepackets.
It is consistent with the nearly constant visibility observed over the positive-$\delta$ range in Fig.~\ref{fig:delta}.
Thus, widening $\tau_s$ produces only a small reduction in mode overlap for the measured linewidths, whereas widening $\tau_i$ leaves the overlap unchanged under the window configuration used here.
In both cases, however, the observed visibility reduction is substantially larger than can be explained by these mode-overlap effects. 

These considerations suggest that multipair emission and background photons are the main causes of the observed visibility reduction.
To quantify their contributions, we derived a model for the coincidence-window dependence of the visibility, incorporating mode overlap, the heralded-signal autocorrelation, and background photons~(see Methods).
The fitted curves agree well with the experimental data in Figs.~\ref{fig:tau_vis}(a) and (b), with the same parameter values used for both measurements. 
Because $\tau_s$ controls the windows for both signal detections whereas $\tau_i$ controls only the window for the second idler detection, the model predicts greater sensitivity of the signal-to-background ratio, and hence the visibility, to $\tau_s$.
We note that this difference is also reflected in the fourfold coincidence rate,  which is more sensitive to $\tau_s$ than to $\tau_i$.

\begin{figure}[t]
  \centering
  \begin{subfigure}{0.3\textwidth}
    \begin{overpic}[width=\textwidth]{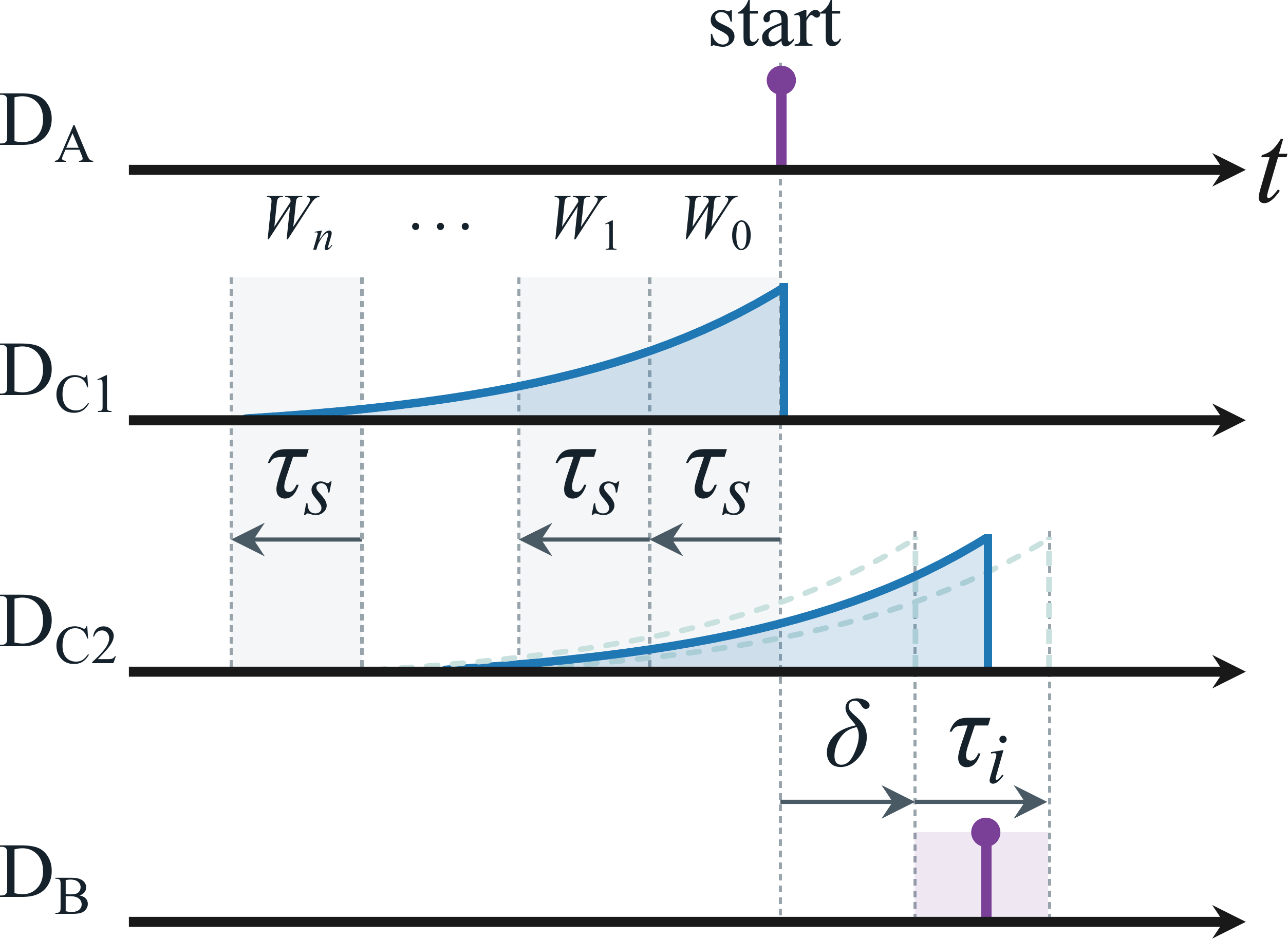}
      \put(-5,72){\textbf{(a)}\label{fig:multi_abst}}
    \end{overpic}
  \end{subfigure}
  \begin{subfigure}{0.45\textwidth}
    \begin{overpic}[width=\textwidth]{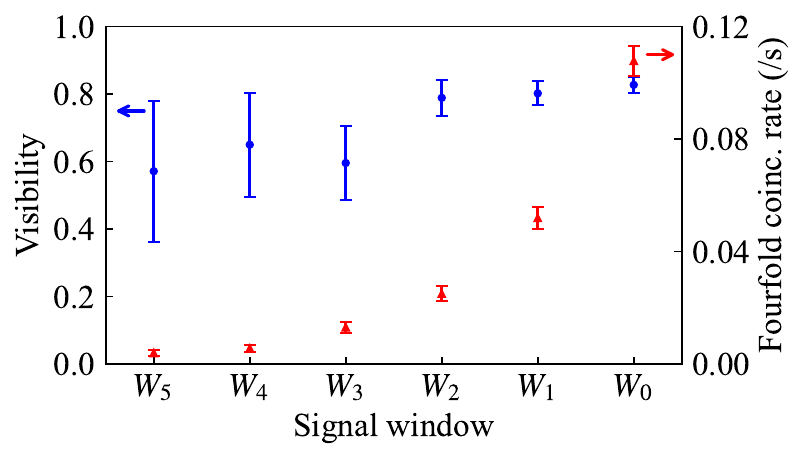}
      \put(0,54){\textbf{(b)}\label{fig:multi_res}}
    \end{overpic}
  \end{subfigure}
  \caption{
    (a) Scheme for two-photon interference using multiple signal windows.
    Adjacent signal windows $W_1,\ldots,W_n$, each of width $\tau_s$, are analyzed separately in addition to $W_0$ shown in Fig.~\ref{fig:4fold_setup}(b).
    (b) Observed interference visibility~(blue circles) and fourfold coincidence rate~(red triangles) for each signal window.
    }
  \label{fig:multi_win}
\end{figure}
Finally, we demonstrate that the exponential wavepacket profiles allow additional high-visibility interference events to be collected using multiple signal windows.
The protocol is illustrated in Fig.~\ref{fig:multi_win}(a). 
The window $W_0$ corresponds to the signal window of width $\tau_s$ used in Fig.~\ref{fig:4fold_setup}(b).
In addition to $W_0$, we collect coincidence events from adjacent windows  $W_1,W_2,\ldots$ of the same width, extending toward earlier times. 
For each window, we retain fourfold coincidences only when both signal detections occur within that window. 
The resulting coincidence counts can then be summed over multiple windows.
By the same argument as above, each window gives the same postselected mode overlap, provided that it lies within the exponential portions of both wavepackets.
At sufficiently high signal-to-background ratios, these windows can therefore yield comparable visibilities, as shown in Fig.~\ref{fig:multi_win}(b), allowing their coincidence counts to be combined to increase the total accepted rate, with smaller contributions from windows farther from the wavepacket peak.

Treating these windows as a single broad window would additionally accept events in which the two signal detections occur in different intervals.
Although these events increase the total coincidence rate, they can reduce the visibility through background contributions and, for unequal wavepacket profiles, temporal-mode mismatch.
Processing the windows separately excludes these additional events while retaining coincidences from multiple portions of the wavepackets.
This strategy could also be applied to entanglement swapping, allowing Bell-state measurement events from multiple temporal windows to be accepted while maintaining a comparable swapped-state fidelity.

\section{Conclusion}
In conclusion, 
we demonstrated densely frequency-multiplexed nonclassical two-photon interference between photons from independent cavity-enhanced SPDC sources, 
with individual channels resolved at a spacing of \SI{6.1}{GHz}.
All measured channels exhibited high interference visibilities well above the classical bound of 0.5, with an average value of 0.85.
The results for adjacent and widely separated channels suggest that similarly high visibilities can be obtained throughout the measured spectral range containing 81 frequency channels.
We also demonstrated a temporal-selection strategy that exploits the exponential wavepackets associated with Lorentzian cavity responses.
When the common signal window samples the exponential portions of both heralded wavepackets, their postselected mode overlap remains unchanged under relative heralding-time shifts, in contrast to the Gaussian case.
The same property allows multiple signal windows of equal width to yield the same postselected mode overlap.
At sufficiently high signal-to-background ratios, these windows yield comparable interference visibilities, allowing their separately evaluated coincidence counts to be combined to increase the total accepted rate.

The PPLN-WRs used here are expected to provide comparable performance over a broad telecom wavelength range of approximately \SIrange{1520}{1600}{nm}~\cite{Ikuta2019,Yamazaki2022}, offering scope for extending frequency multiplexing to a substantially larger number of channels. 
Such an extension could increase entanglement-swapping rates through parallel operation across more frequency channels.
The temporal-selection strategy developed here exploits the exponential wavepacket shape and may therefore also apply to photon interference involving matter-based emitters~\cite{Leong2015,Stolk2022,Shalaev2026} beyond SPDC.

\section{Methods}
\subsection{PPLN waveguide resonator}
Each PPLN-WR satisfies the type-0 quasi-phase-matching condition, in which all interacting light is V-polarized. 
The length of each PPLN-WR is \SI{11.23}{mm}. 
Both end facets of the PPLN-WR are flat-polished and coated with dielectric multilayers.
The coatings are designed to provide singly resonant operation over a broad spectral range in the telecom band, with a transition near \SI{1560}{nm} separating the nonresonant signal band from the resonant idler band. 
In the idler band, which includes \SI{1581}{nm}, both facets have high-reflection~(HR) coatings, with a slightly lower reflectance at the output facet so that photons are preferentially extracted through this facet.
In the signal band, which includes \SI{1540}{nm}, the input facet is HR coated, whereas the output facet is anti-reflection~(AR) coated to suppress resonance.
Both facets are AR coated at the \SI{780}{nm} pump wavelength.

\subsection{Coincidence counts of singly-resonant SPDC photon pairs}
\label{app:coinc}

The coincidence counts of the singly resonant biphoton frequency comb shown in Figs.~\ref{fig:comb}(a) and (b) are modeled~\cite{Yamazaki2022} as a function of the time delay $\tau \equiv t_s - t_i$ of the signal detection relative to the idler detection by
\begin{equation}
\begin{split}
C(\tau) \propto{}& \exp\biggl(-\frac{\tau^2}{4\sigma^2}\biggr) \\
&+ \sum_{j=1}^{\infty} \biggl[
   e^{-2\pi\Delta\nu'\ jT_0} \exp\biggl(-\frac{(\tau - jT_0)^2}{4\sigma^2}\biggr) \\
&\qquad\quad + e^{-2\pi\Delta\nu\ jT_0} \exp\biggl(-\frac{(\tau + jT_0)^2}{4\sigma^2}\biggr)
\biggr],
\end{split}
\label{eq:coinc}
\end{equation}
where $T_0 = 1/\mathrm{FSR}$ is the cavity round-trip time,
$\Delta\nu$ ($\Delta\nu'$) is the cavity linewidth (FWHM) at the idler (signal) wavelength,
and $\sigma$ is the rms timing jitter of each detector, assumed to be identical for the two detectors.
Owing to energy conservation with the CW pump, the signal and idler photons share the same spectrum within each comb line, given by the product of the two cavity Lorentzians; since $\Delta\nu' \gg \Delta\nu$, its FWHM is well approximated by $\Delta\nu$.
The FSR, the FWHM $\Delta\nu$ of each comb line, and the rms timing jitter $\sigma$ quoted in the main text are obtained by fitting Eq.~(\ref{eq:coinc}) to the data for Alice's and Bob's sources.

\subsection{Visibility of the polarization-based two-photon interference}
\label{sec:supp_visibility}

Here, we derive the classically obtained upper bound of 0.5 
on the interference visibility for the polarization-based two-photon interference like conventional HOM interference using a half BS. 
We first derive the interference visibility 
for two heralded photons occupying a single temporal mode each. 
We then expand the visibility form for an arbitrary field 
including multi-mode accidental photons produced under CW pumping. 
In the following analysis, 
we assume that the detection probability is proportional to 
the mean photon number incident on the detector. 
This approximation is valid for weak excitation 
or sufficiently low overall detection efficiency. 
We further make the following two assumptions about the input fields, 
including both the heralded photons and the SPDC background: 

\noindent (i) 
The two input fields are statistically independent. 

\noindent (ii) 
No phase correlation exists within a source. 

\subsubsection{Single-mode case}
\label{sec:supp_single}
The two heralded photons coming from different SPDC sources occupy orthogonal polarization modes of a single spatial mode, labelled $j=\U{A},\U{B}$ for Alice's and Bob's sources, respectively, 
with mean photon numbers $\expect{\hat{N}_j}=n_j$ 
and second-order autocorrelations $g_j=\expect{:\hat{N}_j^2:}/n_j^2$, 
where $\hat{N}_j=\hat{a}_j^\dagger \hat{a}_j$ is the number operator of mode $j$. 
With the HWP at $0^\circ$, the two signal photons are directed to different detectors without being mixed. 
The coincidence probability is 
$P_{\perp} = \expect{\hat{N}\u{C1}\hat{N}\u{C2}}
=\expect{\hat{N}\u{A}}\expect{\hat{N}\u{B}}=n\u{A}n\u{B}$, 
where $\hat{N}\u{C1}$ and $\hat{N}\u{C2}$ are number operators of detected photons at detectors C1 and C2. 

With the HWP at $22.5^\circ$, the two polarization modes are mixed. 
To account for mode mismatch, 
we use primed photon-number operators $\hat{N}'$ 
for components orthogonal to the mode occupied by the photon from Alice's source,
following Ref.~\cite{Tsujimoto2023}.
We write the mean numbers of photons as 
$\expect{\hat{N}\u{A}}=n\u{A}$, $\expect{\hat{N}'\u{A}}=0$ and $\expect{\hat{N}\u{B}+\hat{N}'\u{B}}=n\u{B}$. 
The mode overlap is $M=\expect{\hat{N}\u{B}}/{n\u{B}}$  
which is the fraction of the photons from Bob's source that occupy the mode of Alice's source. 
With 
$g\u{A}=\expect{:\hat{N}\u{A}^2:}/n\u{A}^2$ and 
$g\u{B}=\expect{:(\hat{N}\u{B}+\hat{N}'\u{B})^2:}/n\u{B}^2$,
the coincidence probability is described by 
\begin{align}
  P_{\parallel} 
  &= 
  \expect{:(\hat{N}\u{C1}+\hat{N}'\u{C1})(\hat{N}\u{C2}+\hat{N}'\u{C2}):}\nonumber\\
  &= 
  \frac{1}{4}
  \expect{:(\hat{N}\u{A}+\hat{N}'\u{A}+\hat{N}\u{B}+\hat{N}'\u{B})^2-\hat{X}^2:}, 
\end{align}
where $\hat{X}=\hat{a}\u{A}^\dagger \hat{a}\u{B} + \hat{a}\u{A}'^\dagger\hat{a}\u{B}'+ \U{H.c.}$ describes the interference between the two inputs. 
Under assumptions (i) and (ii), we obtain
$\expect{:(\hat{N}\u{A}+\hat{N}'\u{A}+\hat{N}\u{B}+\hat{N}'\u{B})^2:} = 
n\u{A}^2 g\u{A} + 2n\u{A}n\u{B} +n\u{B}^2g\u{B}$ and 
$\expect{:\hat{X}^2:}=2\expect{\hat{a}\u{A}^\dagger\hat{a}\u{A}}\expect{\hat{a}\u{B}^\dagger\hat{a}\u{B}}=2Mn\u{A}n\u{B}$, respectively. Hence,
\begin{align}
  P_{\parallel} 
  &= 
  \frac{n\u{A}n\u{B}}{2}\left( 
  1-M 
  +\frac{1}{2}\left( \frac{n\u{A}}{n\u{B}} g\u{A} + \frac{n\u{B}}{n\u{A}}g\u{B} \right)
  \right). 
\end{align}
Using the probabilities, 
the visibility defined by $V=1-P_{\parallel}/P_{\perp}$ is given by 
\begin{align}
  V=\frac{1+M}{2}
  -\frac{1}{4}\left(\frac{n\u{A}}{n\u{B}}g\u{A}
  +\frac{n\u{B}}{n\u{A}}g\u{B}\right). 
\label{eq:Vsingle}
\end{align}

$V$ takes 1 as the maximum for the single-photon input~($g\u{A}=g\u{B}=0$) with the perfect mode matching of $M=1$, and is unbounded below. 
In classical wave theory, since $g\u{A}\geq 1$ and $g\u{B}\geq 1$ are satisfied, 
\begin{align}
V \leq \frac{1+M}{2} - \frac{1}{4}\left( \frac{n\u{A}}{n\u{B}}+ \frac{n\u{B}}{n\u{A}}\right)
\leq \frac{M}{2} \leq 0.5 
\label{eq:Vbound}
\end{align}
is obtained. 

It is useful to clarify the relationship between $V$ and the visibility $V\u{HOM}$ of a conventional HOM measurement, in which the two photons
are mixed at a half BS. 
$V\u{HOM}$ is obtained by varying the mode overlap $M$ itself, 
through the relative delay $\Delta t$ between the two photons, 
whereas $M$ is fixed in our setup and the interference is 
switched on and off by the HWP, which corresponds to 
switching the BS in the conventional HOM setting 
between balanced and fully transmitting. 
The HOM visibility $V\u{HOM}$ is defined by 
\begin{align}
V\u{HOM} 
&= \frac{P_\parallel(\Delta t=\infty) - P_\parallel(\Delta t=0)}{P_\parallel(\Delta t=\infty)}. 
\end{align}
From Ref.~\cite{Tsujimoto2023}, we obtain 
\begin{align}
V\u{HOM} &= \frac{M}{1+\frac{1}{2}
\left( \frac{n\u{A}}{n\u{B}}g\u{A} + \frac{n\u{B}}{n\u{A}}g\u{B}\right)}. 
\label{eq:HOM}
\end{align}
Similar to Eq.~(\ref{eq:Vbound}), 
$V\u{HOM}\leq M/2\leq 0.5$ in the classical wave theory. 
From Eqs.~(\ref{eq:Vsingle}) and (\ref{eq:HOM}), we obtain 
\begin{align}
V\u{HOM}=\frac{M}{M+2(1-V)}. 
\label{eq:Vrelation_single}
\end{align}

\subsubsection{Multi-mode case}
\label{app:multimode}
Equation~(\ref{eq:Vsingle}) assumes that each signal photon populates only one mode.
Under CW pumping, however, the coincidence window can contain multiple modes.
We therefore extend the analysis to allow an arbitrary number of populated modes in each input photon and show that Eq.~(\ref{eq:Vsingle}) retains the same form.

In the multimode description, 
we redefine $\hat{N}_j$ as the total photon-number operator for input $j$, 
$\hat{N}_j=\sum_\mu \hat{a}^\dagger_{j\mu}\hat{a}_{j\mu}$, 
where $\{\mu\}$ is any complete orthonormal set of modes common to the two polarizations, and write $T_j=\expect{\hat{N}_j}$. 
The coincidence probability between detectors C1 and C2 after the PBS with the HWP at 0$^\circ$ is $P_{\perp}= T\u{A}T\u{B}$. 
For the HWP at 22.5$^\circ$, the coincidence probability is 
\begin{equation}
  P_{\parallel}
  =\expect{:\hat{N}\u{C1}\hat{N}\u{C2}:}
  =\frac{1}{4}
  \expect{:\left(\hat{N}\u{A}+\hat{N}\u{B}\right)^{2}
  -\hat{X}^{2}:}, 
  \label{eq:Pcoin}
\end{equation}
where 
$\hat{X}= \sum_\mu (\hat{a}^\dagger_{\U{A}\mu}\hat{a}_{\U{B}\mu} + \hat{a}^\dagger_{\U{B}\mu}\hat{a}_{\U{A}\mu})$ 
is the only term that describes interference between the two inputs. 
Under assumptions (i) and (ii), 
\begin{equation}
\expect{:\hat{X}^{2}:}=2\sum_{\mu\mu'}
\expect{\hat{a}^{\dagger}_{\U{A}\mu}\hat{a}_{\U{A}\mu'}}
\expect{\hat{a}^{\dagger}_{\U{B}\mu'}\hat{a}_{\U{B}\mu}} .
\label{eq:X2}
\end{equation}
We introduce the effective overlap of photons from the two inputs as 
\begin{equation}
  \mathcal{O} = \frac{\expect{:\hat{X}^{2}:}}{2T\u{A}T\u{B}}. 
\end{equation}
If each input populates a single mode, Eq.~(\ref{eq:X2}) reduces to
$\expect{:\hat{X}^{2}:}=2T\u{A}T\u{B}M$ and hence $\mathcal{O}=M$, which means 
the effective overlap is the generalization of the mode overlap to an arbitrary number of populated modes. 

Using the autocorrelation of the total field in each input 
$g^{\mathrm{tot}}_j = \expect{:\hat{N}_j^2:}/T_j^2$ and 
$\expect{:(\hat{N}\u{A}+\hat{N}\u{B})^2:}
=g^{\mathrm{tot}}\u{A}T\u{A}^{2}+2T\u{A}T\u{B}+g^{\mathrm{tot}}\u{B}T\u{B}^{2}$, 
we obtain
\begin{align}
  V=\frac{1+\mathcal{O}}{2}
  - \frac{1}{4}\left(
    \frac{T\u{A}}{T\u{B}} g^{\mathrm{tot}}\u{A}
  + \frac{T\u{B}}{T\u{A}} g^{\mathrm{tot}}\u{B}
  \right). 
  \label{eq:Vmulti}
\end{align}
Equation~(\ref{eq:Vmulti}) has exactly the form
of Eq.~(\ref{eq:Vsingle}), with $M$ replaced by
$\mathcal{O}$ and $g_j$ by $g_j^{\mathrm{tot}}$. 

Because the correlation matrices 
$\expect{\hat{a}^{\dagger}_{j\mu}\hat{a}_{j\mu'}}$ appearing in
Eq.~(\ref{eq:X2}) are Gram matrices and hence positive semidefinite, 
$\mathcal{O}\leq 1$ is satisfied just as $M\leq 1$ in the single-mode case. 
Thus, in the classical wave theory, 
Eq.~(\ref{eq:Vmulti}) gives
\begin{align}
  V\le\frac{\mathcal{O}}{2}\le\frac{1}{2}. 
  \label{eq:classical}
\end{align}

For completeness, the comparison with the conventional HOM visibility made in the previous section extends to the multi-mode case as well. 
$V\u{HOM}$ in the multi-mode case is described by 
\begin{align}
V\u{HOM} = \frac{\mathcal{O}(\Delta t=0) - \mathcal{O}(\Delta t=\infty) }{1-\mathcal{O}(\Delta t=\infty) 
+ \frac{1}{2}\left( \frac{T\u{A}}{T\u{B}}g\u{A}^{\U{tot}} + \frac{T\u{B}}{T\u{A}}g\u{B}^{\U{tot}}\right)}.  
\label{eq:HOMmulti}
\end{align}
The accidental photons are stationary and continue to interfere at large
delay, so that $\mathcal{O}(\infty)\neq0$ in general. 
Combining it with Eq.~(\ref{eq:Vmulti}) gives
\begin{align}
V\u{HOM}=\frac{\Delta\mathcal{O}}{\Delta\mathcal{O}+2(1-V)},
\label{eq:Vrelation_multi}
\end{align}
where $\Delta \mathcal{O}= \mathcal{O}(0) - \mathcal{O}(\infty)$ 
with $\mathcal{O}=\mathcal{O}(0)$. 
This is the single-mode relation of Eq.~(\ref{eq:Vrelation_single}) with $M$ replaced by $\Delta \mathcal{O}$.

\subsubsection{Accidental photons}
\label{sec:supp_accidental}

Under CW pumping, each detector receives photons that are uncorrelated 
with the heralding detection. 
We extend the two modes counted by $\hat{N}_j$ and $\hat{N}'_j$ 
in the single-mode case to an orthonormal basis 
common to the two polarizations by adding accidental modes labelled $k$, 
so that
$\hat{\mathcal{N}}_j=\hat{N}_j+\hat{N}'_j+\sum_k \hat{N}_{jk}$, 
where $n_j=\expect{\hat{N}_j+\hat{N}'_j}$ remains the mean number of
heralded photons as in the single-mode case, and
$m_{jk}=\expect{\hat{N}_{jk}}$, $m_j=\sum_k m_{jk}$, which is
finite because detection is restricted to the coincidence window.
For simplicity, 
we introduce two further assumptions about the input fields: 

\noindent (iii) 
The accidental photons populate only the modes $k$, 
and their first-order coherence is diagonal in that basis for both inputs,  $\expect{\hat{a}^{\dagger}_{jk}\hat{a}_{jk'}}=0$ for $k\neq k'$. 

\noindent (iv) 
The accidental light obeys thermal statistics in each mode as 
$\expect{:\hat{a}^{\dagger 2}_{jk}\hat{a}^{2}_{jk}:} = 2m_{jk}^{2}$, 
and carries no photon-number correlation between different modes or 
with the heralded photon.

Since the heralded and accidental photons are independent and the latter
are thermal, assumptions~(iii) and (iv) give the autocorrelation of each
input as
\begin{align}
  \expect{:\hat{\mathcal N}_j^{2}:}
  =g_{\U{h},j}\,n_j^{2}+2n_jm_j+m_j^{2}+\sum_k m_{jk}^{2},
  \label{eq:N2decomp}
\end{align}
where $g_{\U{h},j}$ denotes the autocorrelation of the heralded photons, 
i.e., $g_{j}$ of the single-mode case. 
In this basis, $\hat{X}=\hat{a}\u{A}^\dagger\hat{a}\u{B}+\hat{a}'^\dagger\u{A}\hat{a}'\u{B}+\sum_k \hat{a}_{\U{A}k}^\dagger \hat{a}_{\U{B}k}+ \U{H.c.}$, 
and since the heralded and accidental photons are independent 
and the accidental photons have no coherence between different modes $k$ 
by assumption (iii), Eq.~(\ref{eq:X2}) gives
\begin{align}
  \frac{1}{2}\expect{:\hat{X}^{2}:}
  &= M\,n\u{A}n\u{B} + \sum_k m_{\U{A}k}m_{\U{B}k}.
  \label{eq:Cdecomp}
\end{align}
The first term comes from $\expect{\hat{N}\u{A}}\expect{\hat{N}\u{B}}=Mn\u{A}n\u{B}$ 
and is the interference of the heralded photons. 
The second is that of accidental photons from the two inputs occupying the same
mode. 
Terms in which the heralded photon of one input interferes with
the accidental photons of the other vanish 
because they occupy orthogonal modes under assumption~(iii). 
Substituting these into the definitions of $\mathcal{O}$ and $g^{\rm tot}_j$,  we obtain 
\begin{align}
  \mathcal{O} &= \frac{Mn\u{A}n\u{B}+\sum_k m_{\U{A}k}m_{\U{B}k}}{T\u{A}T\u{B}},
  \label{eq:O}\\
  g_j^{\mathrm{tot}} &= \frac{g_{\U{h},j}n_j^2+2n_jm_j+m_j^{2}+\sum_k m_{jk}^2}{T_j^2}. 
  \label{eq:gj}
\end{align}
Here, we introduce the accidental-to-heralded ratio $\chi_j = m_j/n_j$ 
and the effective number of occupied accidental modes 
$K_j = \left(\sum_k m_{jk}\right)^{2}/(\sum_k m_{jk}^{2})$. 
We make two further assumptions: 

\noindent
(v) The two inputs carry equal numbers of heralded photons, $n\u{A}=n\u{B} = n$. 

\noindent 
(vi) The accidental photons of the two inputs share the same mode distribution, $m_{jk}=m_j p_k$ with $\sum_k p_k=1$, so that $K\u{A}=K\u{B}=K$. 

\noindent 
Substituting Eqs.~(\ref{eq:O}) and (\ref{eq:gj}) into Eq.~(\ref{eq:Vmulti}), 
we obtain
\begin{align}
  V=\frac{\dfrac{1+M}{2}-\dfrac{\bar{g}\u{h}}{2}-\Delta}
  {\left(1+\chi\u{A}\right)\left(1+\chi\u{B}\right)},
  \label{eq:final}
\end{align}
where 
\begin{align}
 \bar{g}\u{h} = \frac{g_{\U{h},\U{A}}+g_{\U{h},\U{B}}}{2}, 
 \end{align}
and the asymmetry term is 
\begin{align}
  \Delta=\frac{(\chi\u{A}-\chi\u{B})^2}{4}\left( 1+\frac{1}{K}\right),
  \label{eq:Delta}
\end{align}
which vanishes for balanced inputs. 
For the window widths used in this work, 
its relative contribution is at most of order $10^{-2}$, so we neglect it.
Equation~(\ref{eq:final}) then has the same form as Eq.~(\ref{eq:Vsingle}) divided by $(1+\chi\u{A})(1+\chi\u{B})$. 
Assumptions (iii) and (vi) are not essential. 
Without them, additional terms appear in Eqs.~(\ref{eq:N2decomp}) and (\ref{eq:Cdecomp}), describing accidental photons in the same mode as a heralded photon, 
which bunch with the heralded photon of the same input and interfere with that of the other input. Equation~(\ref{eq:final}) still holds, 
with $\Delta$ consisting only of terms proportional to the difference between the first-order correlations of the accidental photons of the two inputs, 
which vanish when these are identical. 
Because the contributions of the stationary accidental photons to $\mathcal O$ do not depend on the delay, 
they cancel in $\Delta {\mathcal O}$ of Eq.~(\ref{eq:HOMmulti}), 
leaving $\Delta {\mathcal O} = Mn\u{A}n\u{B}/(T\u{A}T\u{B})=M(1+\chi\u{A})^{-1}(1+\chi\u{B})^{-1}$. 

\subsubsection{Application to the experiment}
\label{sec:supp_window}

We apply the visibility model derived above to the experimental results shown in Figs.~\ref{fig:tau_vis}(a) and (b).
We first express the mode overlap and background contributions as functions of the coincidence-window widths and relative delay.
Coincidences are counted only within a signal window of width $\tau_s$,
common to the two detectors and referenced to the heralding detection of Alice's source,
which projects the detected field onto the interval $[-\tau_s,0]$.
For the heralded photons, the projection acts as a linear loss:
it leaves $g_{\U{h},j}$ unchanged and replaces $M$,
the overlap of the full wave packets ($M_\infty$ in the main text),
by the overlap of the truncated wave packets, $M(\tau_s,\tau_i,\delta)$,
given by
\begin{align}
  &M(\tau_s,\tau_i,\delta)
  \nonumber\\
  &\quad=\frac{\displaystyle\int_\delta^{\delta+\tau_i}\!dt_h\,
  \Bigg|\int_{-\tau_s}^{0}\!dt\,\psi\u{A}^*(t)\,\psi\u{B}(t-t_h)\Bigg|^2}
  {\displaystyle\int_{-\tau_s}^{0}\!dt\,|\psi\u{A}(t)|^2
  \cdot\int_\delta^{\delta+\tau_i}\!dt_h\int_{-\tau_s}^{0}\!dt\,|\psi\u{B}(t-t_h)|^2},
  \label{eq:Mgen}
\end{align}
where $t_h$ is the delay of the heralding detection of Bob's source relative to that of Alice's source,
accepted within $[\delta,\delta+\tau_i]$.
For the wave packets of Eq.~(\ref{eq:wp}) and $\delta\geq0$,
$\psi\u{B}(t-t_h)=e^{-\pi\Delta\nu\u{B}t_h}\,\psi\u{B}(t)$ for $t\leq0$,
so that the factor depending on $t_h$ cancels between the numerator and the denominator.
Equation~(\ref{eq:Mgen}) therefore reduces to a form independent of $\tau_i$ and $\delta$,
\begin{align}
  M(\tau_s)=M_\infty
  \frac{\left(1-e^{-\pi(\Delta\nu\u{A}+\Delta\nu\u{B})\tau_s}\right)^2}
  {\left(1-e^{-2\pi\Delta\nu\u{A}\tau_s}\right)\left(1-e^{-2\pi\Delta\nu\u{B}\tau_s}\right)},
  \label{eq:Mts}
\end{align}
where $M_\infty$ is given by Eq.~(\ref{eq:M}).

For the numerical analysis, we represent the total stationary accidental background
within the signal window by an effective mean photon number $m_j\propto\tau_s$,
whereas $n_j\propto 1-e^{-2\pi\Delta\nu_j\tau_s}$ for the heralded photons.
We identify $\chi_j=m_j/n_j$ with the noise-to-signal ratio of source $j$ within the window,
neglecting corrections due to the mode overlap between the heralded and accidental photons.
In the four-fold measurement, the heralding detection of Bob's source is accepted
within an idler window of width $\tau_i$ after that of Alice's source, i.e., $\delta=0$.
Since, as noted above, $\psi\u{B}(t-t_h)=e^{-\pi\Delta\nu\u{B}t_h}\psi\u{B}(t)$ for $t\leq0$,
the number of heralded photons of Bob's source within the signal window is reduced by $e^{-2\pi\Delta\nu\u{B}t_h}$.
Averaging this factor over $t_h$ uniformly distributed in $[0,\tau_i]$
multiplies $n\u{B}$ by $F(\tau_i)$, so that
\begin{align}
  \chi\u{A}(\tau_s)&=\frac{R\u{A}\tau_s}{1-e^{-2\pi\Delta\nu\u{A}\tau_s}},
  \nonumber\\
  \chi\u{B}(\tau_s,\tau_i)&=\frac{R\u{B}\tau_s}{\left(1-e^{-2\pi\Delta\nu\u{B}\tau_s}\right)F(\tau_i)},
  \nonumber\\
  F(\tau_i)&=\frac{1-e^{-2\pi\Delta\nu\u{B}\tau_i}}{2\pi\Delta\nu\u{B}\tau_i},
  \label{eq:chi_window}
\end{align}
where $R_j$ is the rate of accidental photons divided by the number of heralded photons
in the full wave packet.

Combining these and neglecting $\Delta$,
the visibility in Eq.~(\ref{eq:final}) is given as a function of the window widths by
\begin{align}
  V(\tau_s,\tau_i)=\frac{1+M(\tau_s)-\bar{g}\u{h}}
  {2
  \left(1+\chi\u{A}(\tau_s)\right)
  \left(1+\chi\u{B}(\tau_s,\tau_i)\right)} .
  \label{eq:Vmodel}
\end{align}
From the best fit of Eq.~(\ref{eq:Vmodel}) to the data in Figs.~\ref{fig:tau_vis}(a) and \ref{fig:tau_vis}(b)
with the common fitting parameters $R\u{A}$, $R\u{B}$, and $\bar{g}\u{h}$,
we obtain $R\u{A}\simeq3.76\times10^{7}\,\U{s}^{-1}$,
$R\u{B}\simeq2.45\times10^{7}\,\U{s}^{-1}$, and $\bar{g}\u{h}\simeq0.14$.
For $\tau_i=\SI{500}{ps}$, the fit gives
$(\chi\u{A},\chi\u{B})\simeq(0.046,\,0.049)$ at $\tau_s=\SI{500}{ps}$
and $(0.34,\,0.26)$ at $\tau_s=\SI{9}{ns}$.
In both figures, the fitted curves agree well with the experimental results.

\section*{Data availability}
The data that support the findings of this study are available 
from the corresponding author on reasonable request.

\section{references}

\section*{Acknowledgements}
T.Y. and R.I. acknowledge members of Quantum Internet Task Force~(QITF)
for comprehensive and interdisciplinary discussions of the quantum internet.
This work was supported by JST FOREST Program~(JPMJFR222V); 
R \& D of ICT Priority Technology~(JPMI00316); 
JST Moonshot R \& D (JPMJMS256K); 
MEXT/JSPS KAKENHI (JP25K01263), 
and Asahi Glass Foundation.

\section*{Author Contributions}
K.H. and R.I. planned the research.
K.H. carried out the experiments.
K.H. and R.I. analyzed the data.
All authors contributed to the discussions and interpretations.
K.H. wrote the manuscript with input from all authors.

\section*{Competing Financial Interests}
The Authors declare no Competing financial and non-financial interests.

\end{document}